\documentclass{article}

\usepackage{PRIMEarxiv}
\usepackage[utf8]{inputenc}
\usepackage[T1]{fontenc}
\usepackage{hyperref}
\usepackage{url}
\usepackage{array}
\usepackage{booktabs}
\usepackage{amsfonts}
\usepackage{microtype}
\usepackage{fancyhdr}
\usepackage{graphicx}
\graphicspath{{figures/}}
\usepackage{amsmath,amssymb,amsthm}
\usepackage[normalem]{ulem}
\usepackage{tikz}
\usetikzlibrary{arrows.meta,positioning,calc}
\usepackage{placeins}

\newcommand{\papertitle}{Acceptance Bands for Evaluation and Reward Modeling in Legal Drafting}

\title{\papertitle}

\author{
  Scott C. Worland \\
  Norm \\
  New York, NY \\
  \texttt{scott@norm.ai} \\
  \And
  Matt Neary \\
  Norm \\
  New York, NY \\
  \texttt{matt@norm.ai} \\
  \And
  Anthony Alers \\
  Norm \\
  New York, NY \\
  \texttt{aalers@norm.ai} \\
}

\begin{document}
\maketitle
\raggedbottom
\suppressfloats[t]

\begin{abstract}
An attorney's delivered work product is one of several ways to serve a client's
objectives. Attorneys use the circumstances of a matter and their judgment to
choose among competing negotiation priorities. An artificial intelligence (AI)
system that learns only to reproduce one delivered markup can therefore treat
other appropriate choices as errors. We develop an acceptance-band framework
for evaluating these alternatives and estimating reward signals from live legal
work. A Bayesian model estimates recurring patterns in attorney decisions,
recorded context, and variation between reviews. We represent its estimated
range of acceptable decisions on two axes. Recall measures coverage of
contextually supported interventions, and precision measures their selectivity.
Their tradeoff describes the acceptance frontier within these coordinates. The
coordinates summarize drafting decisions rather than rank the value of deals
delivered to clients. In a case study of venture financing work, we reserved each matter's revisions
in turn, estimated the model from the other matters, and tested its predictions
against the reserved revisions. The model
predicted where attorneys would make changes and assigned most delivered
markups to the estimated band. It distinguished those markups from the received
counterparty drafts and random-edit comparisons.
This framework supports constructing reward signals for reinforcement learning.
Training and continually updating a drafting system with those signals remain
for future research.
\end{abstract}


\section{Introduction}
\label{sec:introduction}

In an AI-native law firm, a system of artificial intelligence (AI) agents prepares initial legal work products using client instructions, matter documents, and precedent. We use \emph{matter} to mean a distinct client assignment with its own instructions and documents, such as reviewing the documents for a financing transaction. For each matter, an agent produces a draft $\hat y$, and a supervising attorney retains, deletes, or rewrites its content before sending the final work product $y^\star$ to the client. The attorney uses the client's instructions and the circumstances of the matter to decide which terms to seek, retain, or concede. A matter may involve several rounds of this process. We call each round ending in delivered work a \emph{review}. These reviews arise during ordinary legal work and provide recurring evidence about the AI system's performance.

An AI system can learn from attorney reviews by changing how it prepares drafts for future matters. One approach scores the system by how closely its draft matches the attorney's final work product. Attorney corrections make the final work product a useful example. Yet an exact-match score counts every difference as an error, including differences that reflect another appropriate way to serve the client.

Law contains open-textured concepts whose application depends on context. Terms such as reasonableness and good faith require interpretation of the facts and a balance of competing principles~\cite{guitton2025opentexture}. This need for judgment leaves room for different defensible drafting choices. Three features of legal work motivate distinguishing agreement with one markup from client acceptability.

First, negotiation can admit several acceptable outcomes. The zone of possible agreement comprises bargains that meet the parties' reservation values~\cite{raiffa2002, lax2006}. Several outcomes within this zone may satisfy the client while offering different advantages. Work products that advance different defensible positions may therefore be acceptable.

Second, judgments vary between reviewers. Legal document review and information retrieval both show disagreement among reviewers~\cite{grossman2011tar, voorhees2000variations}. An attorney revision can reflect a substantive correction or a choice among acceptable alternatives.

Third, raising marginal issues can distract the parties from the client's most important negotiation objectives. In a hypothetical negotiation, pressing a minor procedural point might put a more important concession at risk. The attorney's choice to leave that point unchanged can therefore advance the client's overall interests. The relevant balance depends on the deal context and the client's priorities. Information retrieval offers a useful analogy, in which selecting more potentially relevant items trades coverage against precision~\cite{lewis1995}.

Together, these considerations motivate an acceptance set containing more than one work product. Let $x$ denote the matter context, including the task, client instructions, applicable sources, and information available when the draft was prepared. Let $\mathcal Y$ be the space of candidate work products. We define the acceptance set as
\begin{equation}
\label{eq:acceptance-set}
\mathcal A(x)=\{y\in\mathcal Y:\text{the client would accept }y\text{ as delivered work for }x\}.
\end{equation}
This set is only partly observed. We treat the attorney's delivered work product ($y^\star$) as an observed example of client-accepted work, so $y^\star\in\mathcal A(x)$. The record contains that chosen markup. It does not reveal every other markup that would have served the same client's objectives.

We describe a work product using two measures. \emph{Required-protection recall} $r_x(y)$ measures the coverage of interventions supported by the task and context. In plain language, it asks how much of the work attorneys would tend to undertake is represented in the draft. \emph{Intervention precision} $p_x(y)$ measures selectivity. It asks how consistently the draft's choices to change or retain terms agree with those context-dependent judgments. The measures range from 0 to 1 and cover the complete markup, including unchanged text. They summarize patterns of intervention, not the economic value of a deal or satisfaction of every client instruction. Section~\ref{sec:scoring} defines their probability-based calculation.

\begin{figure}[htbp]
\centering
\includegraphics[width=0.62\textwidth]{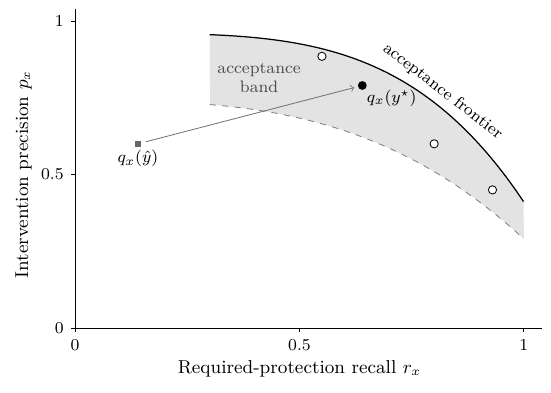}
\caption{Illustrative example of an idealized acceptance band. For matter context $x$, $q_x(y)=(r_x(y),p_x(y))$ places draft $y$ by its required-protection recall and intervention precision. The shaded band $q_x(\mathcal A(x))$ contains the coordinates of work products the client would accept. Its nondominated edge is the acceptance frontier within these two measures. The coordinates do not rank overall deal favorability. The arrow denotes the attorney's revision of the agent draft $\hat y$ into delivered work $y^\star$. Hollow circles represent acceptable alternatives whose differences from $y^\star$ would be penalized by training for an exact match. The attorney chooses among approaches using the client's priorities and deal context. The shape and cutoffs are illustrative. Figure~\ref{fig:multiples} shows the estimated bands from the study.}
\label{fig:frontier}
\end{figure}

The recall--precision coordinates of a draft are $q_x(y)=(r_x(y),p_x(y))$. We call the coordinates occupied by acceptable work products, $q_x(\mathcal A(x))$, the \emph{acceptance band}. Its shape depends on the matter and may be irregular or disconnected. The \emph{acceptance frontier} retains the nondominated pairs within that band,
\begin{equation}
\label{eq:acceptance-frontier}
\mathcal F(x)=\operatorname{ND}\{(r_x(y),p_x(y)):y\in\mathcal A(x)\}.
\end{equation}
Here $\operatorname{ND}$ retains a pair if no acceptable output has at least as much recall and precision and is strictly better in one of those two measures. The frontier therefore describes a tradeoff within the chosen coordinates. It does not rank the overall favorability of negotiated terms. Attorneys select among possible approaches using deal circumstances and client priorities that these two measures cannot fully express. Different points can consequently represent sound, client-favorable judgments. Several documents can also share the same coordinates, so location in the band alone cannot establish client acceptability. The schematic illustrates this projected tradeoff (Figure~\ref{fig:frontier}). An acceptable draft need not exactly match $y^\star$. A training rule that requires an exact match to $y^\star$ would penalize those alternatives.

In reinforcement learning (RL), a system receives a numerical reward for its actions and changes its behavior to increase future reward~\cite{sutton2018reinforcement}. Human feedback can help define such rewards when desired behavior is difficult to specify directly~\cite{christiano2017preferences}. For legal drafting, the question is how to derive a reward that recognizes appropriate alternatives to a reference markup. The acceptance-band framework addresses the construction of that signal. This paper estimates and evaluates the signal. Optimizing a drafting system with it, including continual learning from later reviews, remains for future research.

We address two questions. First, can records of live legal work support the concept of an acceptance band and a model that estimates it? Second, how well does that model predict an attorney's decisions on a matter whose revisions it has not been shown? Our case study uses records from Norm Law, an AI-native law firm affiliated with the authors' organization~\cite{normlaw2026}. We link agent drafts and delivered markups to the context available before each review. For each test matter, we estimate the model from the other matters and then compare its predictions with the reserved attorney revisions. The representation can be used wherever recurring legal decisions can be identified. Its empirical performance is assessed here within one firm and one practice area.

The case study supports estimating an acceptance band from those records. The model includes 18 of the 20 delivered markups in its estimated band and distinguishes them from the counterparty drafts and random-edit comparisons. It also predicts where attorneys make changes on the reserved matters, with a ranking score of 0.85 on a scale where 0.5 is chance and 1 is perfect ranking. These results concern a research model of attorney decisions, not a determination of the best achievable terms for any client.

\FloatBarrier
\section{Methods}
\label{sec:methods}

\subsection{From legal work to recurring decisions}
\label{sec:lwm}

A world model represents an agent's environment and predicts the consequences of its actions~\cite{craik1943, ha2018worldmodels}. For a drafting agent, one consequence is the attorney's response to its draft. A law firm designed around an AI-native workflow can record agent activity and attorney review in the same system from the outset. This makes it possible to preserve the draft, the delivered work, and the information available between them as one connected record. Our legal world model links those records to a model of attorney decisions. We first extract comparable decisions, then estimate how often attorneys make each decision in a given context.

\begin{figure}[htbp]
\centering
\includegraphics[width=\textwidth]{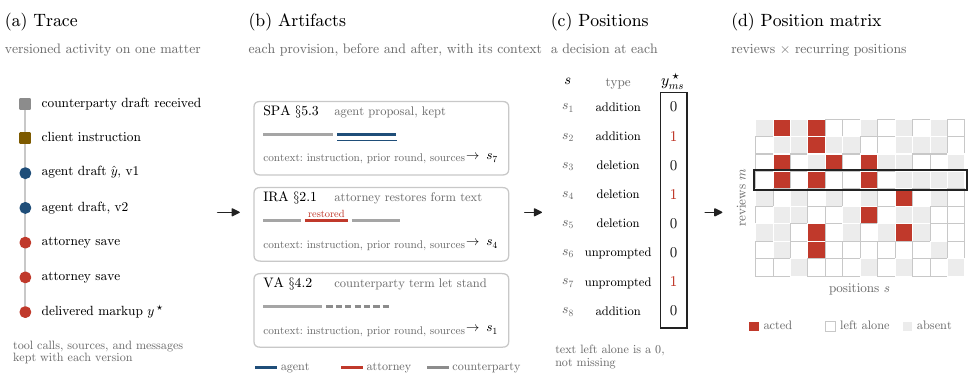}
\caption{From legal work to a position matrix. (a)~The versioned record of one matter includes the counterparty's draft, instructions, saved agent and attorney drafts, delivered markup, and the sources, tool calls, and messages behind them. (b)~Each artifact records a distinct content unit before and after revision, who changed it, and the context available before the change. (c)~Artifacts are assigned to recurring positions. A value of 1 records a substantive change from the received document, and 0 records text left unchanged. (d)~Reviews form rows and positions form columns. The review illustrated in (a)--(c) is outlined. A gray cell means that the position is absent, which differs from leaving present text unchanged. All values are illustrative.}
\label{fig:distill}
\end{figure}

The firm's platform keeps a versioned activity trace for each matter. It records agent invocations, tool calls, retrieved sources, messages, and every saved document version (Figure~\ref{fig:distill}a). The trace connects what the agent produced with what the attorney delivered. From it we extract \emph{artifacts}, semantically distinct units of content such as a contractual provision. Stable identifiers align each artifact across versions. We can therefore distinguish retained, rewritten, added, and deleted content and attribute changes to the agent, attorney, or counterparty. Each artifact retains links to the surrounding provisions, client instructions, earlier rounds, and sources available before the change (Figure~\ref{fig:distill}b).

Comparing reviews across matters requires a common unit of decision. We call this unit a \emph{position}. It identifies the same substantive choice wherever that choice recurs. For example, counterparties may insert a clause at the same provision of a model form in several matters. Each inserted clause is an artifact; the recurring choice of whether to challenge that clause is a position. Other positions concern restoring a deleted form sentence or changing a provision without a counterparty departure. Positions identify comparable choices rather than identical wording.

For review $m$ and position $s$, the delivered decision $y^\star_{ms}$ is 1 if the markup substantively changes the received text there and 0 if it leaves it unchanged. A \emph{markup} comprises the documents in a review, including both changes and unchanged text. The position matrix has one row per review and one column per recurring position (Figure~\ref{fig:distill}c,d). Lawyers' use of model forms and provision-by-provision negotiation makes these decisions recur~\cite{kahan1997standardization, smith2006modularity}. A position absent from a review is unobserved. A present position left unchanged is an observed zero. Recording both changes and unchanged content lets us estimate how often attorneys act. Earlier agent proposals and attorney drafts remain separate from the delivered decision and can supply context for its prediction.

\subsection{Case study}
\label{sec:case}

The case study uses certain venture financing data from Norm Law. The firm has completed hundreds of matters of this type over the past few months. We examine records from May to November 2026 and deliberately select a subset for this analysis. We require matters based on the National Venture Capital Association (NVCA) model forms, with the firm representing the lead investor in reviewing a counterparty draft and with the agent's first draft on record. These and other restrictions yield 20 reviews across 14 matters.

For each selected review, the record contains the counterparty draft as received, the agent's first draft, and the delivered markup. The 20 reviews comprise 81 delivered documents, 76 of them drafted by the agent. For each document, the agent's first draft is the first version it saved or, in later matters, the edits it first proposed to the attorney, applied to the counterparty draft. Documents on which the agent made no changes were provided to the attorney without edits. Across 1,462 recurring positions, the delivered reviews provide 8,606 decisions, including 649 actions. Fourteen reviews are first markups and six respond to a counterparty reply.

In a typical matter, the firm reviews five primary agreement documents from company counsel. These are the certificate of incorporation and the stock purchase, investors' rights, voting, and right of first refusal agreements. We aggregate positions across those documents within each review. The model retains document-specific effects, as described below. We distinguish three position types.
\begin{enumerate}
\renewcommand{\labelenumi}{(\arabic{enumi})}
\item A counterparty addition is text inserted relative to the model form. Acting means striking or substantively rewriting that text.
\item A counterparty deletion is a form sentence removed from the received draft. Acting means restoring it.
\item An unprompted position is a provision the attorney can change without a corresponding counterparty addition or deletion.
\end{enumerate}

We record context available before each review. This includes the position's state in the previous round and whether the firm changed it or left it unchanged in an earlier delivered review. Appendix~\ref{app:requests} examines additional context from client requests, and Appendix~\ref{app:record} examines the agent's first draft. A language model codes client requests by provision using the term sheet, client emails, and attorney instructions dated before the review. It does not see the delivered markup. The coding distinguishes requests already met by the received text, requests requiring attention, and points the client has conceded. The presence of a request therefore does not by itself imply that the attorney should edit that position. We exclude instructions originating solely in the attorney's own judgment, since those are part of the decision to be predicted.

\subsection{Modeling attorney decisions}
\label{sec:model}

We fit a hierarchical Bayesian probit model with partial pooling. Reviews repeat some decisions but differ in their context and in the attorney's choices. Some positions occur often, while others appear only a few times. Partial pooling estimates each position's tendency to be changed while sharing information among positions of the same type. This structure approximates the process that generates the observed reviews.

The model adds contributions from the position, recorded context, and differences between reviews. Their sum is an unobserved tendency to act. The probit link converts that tendency to a probability using the standard normal distribution function. For review $m$ and position $s$ of type $k(s)$ in document $d(s)$,
\begin{equation}
\label{eq:model}
y^\star_{ms}=\big[\,\underbrace{\zeta_s}_{\text{position}}+\underbrace{\delta^\top x_{ms}}_{\text{context}}+\underbrace{u_m+v_{m,k(s)}+w_{m,d(s)}}_{\text{review}}+\underbrace{\varepsilon_{ms}}_{\text{residual}}>0\,\big],\qquad \varepsilon_{ms}\sim N(0,1).
\end{equation}
The brackets equal 1 when the enclosed condition holds and 0 otherwise. The position effect ($\zeta_s$) describes the tendency to change position $s$ before accounting for its recorded context and review. Position effects share a distribution within each of the three types defined above. Estimates for rarely observed positions consequently depend more on that shared distribution.

The context vector ($x_{ms}$) records the position's prior-round state and negotiation history. Its coefficients ($\delta$) determine how those recorded conditions change the tendency to act. The review effects describe an overall tendency to make changes ($u_m$), additional differences by position type ($v_{m,k(s)}$), and additional differences by document ($w_{m,d(s)}$). For example, a review may make more changes in the investors' rights agreement than its positions and recorded context predict. These effects can reflect both the matter's circumstances and the attorney's preferences. The pooled model cannot separate those sources directly. The residual ($\varepsilon_{ms}$) represents remaining variation at individual decisions. This is a probit counterpart of a Rasch model with crossed effects~\cite{lord1980, baayen2008}. Appendix~\ref{app:model} gives the priors.

We fit the model in Stan~\cite{carpenter2017stan}. To evaluate a matter, we reserve all of its attorney revisions and estimate the position and context effects using only the other matters. We then give the model the reserved matter's pre-review context, predict its decisions, and compare those predictions with the reserved revisions. This procedure tests predictions against decisions that were unavailable when those effects were estimated. We average predictions over the fitted distributions of review effects because the new review's effects are unknown. A position absent from the training records receives an effect drawn from the fitted distribution for its type. Appendix~\ref{app:diagnostics} reports convergence and predictive checks. Appendix~\ref{app:evaluation} describes the comparison drafts and supporting analyses.

We assess prediction using the firm action rate ($\bar y_s$), the model's probability of an action at position $s$ for a review drawn from the fitted population. Consider one position the attorney changed and another the attorney left unchanged. The model orders that comparison correctly if it assigns a higher probability of change to the first position. The area under the receiver operating characteristic curve (AUC) summarizes the fraction of such comparisons ordered correctly, with tied predictions counting as one half. An AUC of 0.5 indicates chance ordering and 1 indicates perfect ordering. This measures the model's ability to distinguish likely changes from likely non-changes. It is not the percentage of all positions classified correctly.

\subsection{Scoring drafts and estimating acceptance}
\label{sec:scoring}

We derive draft scores and acceptance estimates from the fitted model. These \emph{derived quantities} summarize predicted decisions and comparisons between drafts. We calculate them from posterior draws of the model parameters and average the reported estimates over draws. They are model-based estimates rather than additional observations of client acceptance.

Within each posterior draw used for acceptance calculations, we generate simulated reviewer profiles by sampling the fitted review effects. A profile represents one possible pattern of action probabilities for the matter. It is not an actual attorney asked to judge a draft. Simulated reviewer $j$ has action probability $\pi_{js}=\Phi(\zeta_s+\delta^\top x_{ms}+u_j+v_{j,k(s)}+w_{j,d(s)})$, where $\Phi$ is the standard normal distribution function. We use two summaries of these probabilities. The \emph{reference action probability} ($\pi_s$) sets the review effects to zero. The \emph{firm action rate} ($\bar y_s$) averages the probabilities across sampled reviewers,
\[
\pi_s=\Phi(\zeta_s+\delta^\top x_{ms}),\qquad \bar y_s=\mathbb E_j\,\pi_{js}.
\]
The first provides a common reference for scoring drafts of the same matter. The second averages over the variation between simulated reviews.

For a candidate markup $y$, let $y_s=1$ if it acts at position $s$ and 0 otherwise. An action receives agreement weight $\pi_s$ and disagreement weight $1-\pi_s$. An unchanged position receives omission weight $\pi_s^2$, the probability that two independent decisions with probability $\pi_s$ would both call for an action there. This scoring convention gives less weight to omissions of less frequently chosen actions. For example, $\pi_s=0.2$ gives omission weight 0.04, whereas $\pi_s=0.8$ gives weight 0.64. The weights describe the frequency of modeled decisions. They do not measure the value of a term to the client or imply that an attorney should make every action that another attorney might consider.

Let $T$ contain the positions where the received document proposes a counterparty addition. Leaving such a term unchanged is also a substantive choice. Precision therefore accounts for an action's disagreement weight, $1-\pi_s$, and an unchanged counterparty addition's disagreement weight, $\pi_s$. The scores are ratios of weighted counts~\cite{lewis1995},
\begin{equation}
\label{eq:precision-recall}
r_x(y)=\frac{\sum_s \pi_s\,y_s}{\sum_s \pi_s\,y_s+\sum_s \pi_s^2\,(1-y_s)},
\qquad
p_x(y)=1-\frac{\sum_{s} y_s\,(1-\pi_s)\;+\;\sum_{s\in T} (1-y_s)\,\pi_s}{\sum_{s} y_s\;+\;\sum_{s\in T}(1-y_s)}.
\end{equation}
Recall ($r_x(y)$) compares the weight of actions taken with that weight plus the discounted omissions. Precision ($p_x(y)$) is one minus the average disagreement weight across actions and retained counterparty additions. With no actions, recall is 0. With actions at every position, recall is 1. If a denominator is zero, the implementation sets recall to 0 or precision to 1, respectively. All drafts of a matter use the same reference probabilities. The scores measure agreement with modeled attorney decisions. Their interpretation depends on the attorney's role in advancing the client's objectives, as discussed below.

We define a model-based acceptance rule for each simulated reviewer. It compares the candidate's actions with the actions expected under that profile. The candidate must include enough of the profile's likely actions without adding too many actions that the profile would usually leave unchanged,
\begin{equation}
\label{eq:consensus}
\textstyle\sum_s y_s\pi_{js}\;\ge\;(1-\tau_r)\sum_s\pi_{js}^2
\qquad\text{and}\qquad
\sum_s y_s(1-\pi_{js})\;\le\;(1+\tau_p)\sum_s\pi_{js}(1-\pi_{js}).
\end{equation}
The first check limits the weighted shortfall in actions relative to the simulated profile. The second limits weighted disagreement from additional actions. The tolerances ($\tau_r$ and $\tau_p$) allow differences between drafts. Larger values permit greater shortfalls or excesses. The observed markups do not directly measure how attorneys would judge the unobserved alternatives. For the main analysis, we fix the tolerances at values calibrated from mutual acceptance of drafts sampled from an earlier fitted corpus that overlaps the current sample. Recalibration on the current reviews provides a sensitivity check (Appendix~\ref{app:model}).

The modeled acceptance score, or consensus ($\alpha_x(y)$), is the fraction of simulated profiles for which the markup passes both checks. It ranges from 0, when the markup passes for no profile, to 1, when it passes for all profiles. The estimated acceptance set $\hat{\mathcal A}(x)=\{y:\alpha_x(y)\ge\tfrac12\}$ contains markups passing the rule for at least half of those profiles. Their recall--precision coordinates form the estimated band, whose nondominated edge is the estimated frontier.

The attorney's role as the client's agent motivates using delivered decisions as evidence about contextually appropriate choices~\cite{samuelson1948, aba2024modelrules}. The model extends that observed evidence to unobserved alternatives. Its acceptance scores are a research proxy, not observed votes by attorneys or clients. A score outside the estimated band can reflect limitations of the recorded context, the model, or the acceptance rule. It does not establish that a delivered markup served the client less well than an alternative. The model also omits the wording of a change, which requires separate substantive assessment.

\subsection{Data handling and research use}
\label{sec:data-handling}

The following statement concerns the Bayesian inference model studied here.

All client data were maintained under logical segregation within an isolated, single-tenant environment hosted in the cloud infrastructure of Norm Law (``NL''). The inference model described in this paper was developed and used solely for research purposes and was at no time deployed in a production environment. Following completion of training, the model and all derived data were deleted.

\section{Results and discussion}
\label{sec:results}
\label{sec:discussion}
\suppressfloats[t]

The results address the two questions posed in the Introduction. First, we ask whether live legal work supports the concept of an acceptance band and a model that estimates it. Second, we ask how well the model predicts an individual attorney's decisions before seeing that matter's revisions. The final subsection considers what the model captures, what it leaves unresolved, and how its estimates could supply reward signals for future AI training.

\subsection{Live legal work supports an estimated acceptance band}
\label{sec:band}

The records support estimating a range of drafting choices rather than treating one specific markup delivered to the client as the only acceptable output. The estimated band contained 90\% of delivered markups, including 100\% of first-round markups. The remaining 10\% came from later rounds, when attorneys made fewer changes.

The band also distinguished delivered work from comparison drafts. Only 43\% of first-round agent drafts fell inside it (Table~\ref{tab:drafts}). Random markups made exactly as many changes as the delivered markup but chose the positions at random. In every first-round review, their mean modeled acceptance remained below the band's threshold. Thus, the model distinguished which terms were changed, even when the number of changes was the same. This comparison concerns the model's response to the pattern of interventions, rather than an independent legal assessment of each random draft.

Every received counterparty draft also fell outside its estimated band. This is a basic check of the scoring convention, which assigns zero recall to a document with no changes, including one whose received terms already meet the client's objectives.

\begin{figure}[!htbp]
\centering
\includegraphics[width=\textwidth]{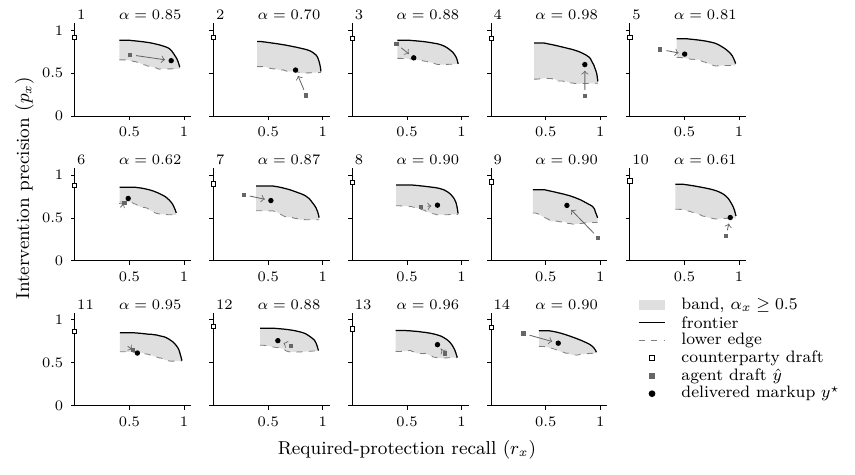}
\caption{Estimated acceptance bands for the 14 first-round reviews. For each panel, the model was shown revisions from the other matters but none from the matter displayed. The shaded band approximates the coordinates of candidate markups passing the acceptance rule for at least half of the simulated reviewer profiles. These profiles come from the fitted model, not additional attorney assessments. The consensus $\alpha$ is the fraction of profiles for which the delivered markup $y^\star$ passes both checks. Arrows connect the agent's first draft $\hat y$ to $y^\star$. The vertical left edge closes the plotted region at the lowest recall among the accepted candidates generated for that panel. It is a finite-candidate plotting boundary, not a universal minimum level of client protection (Appendix~\ref{app:draft-comparisons}). Panel 7 is the example discussed in the text and in Figure~\ref{fig:learning}.}
\label{fig:multiples}
\end{figure}

The model assigned acceptance to multiple combinations of recall and precision, not just to the coordinates of the delivered markup (Figure~\ref{fig:multiples}). In panel 7, for example, modeled acceptance rose from 19\% for the agent draft to 87\% for the delivered markup. Other candidate markups also fell inside the band. These alternatives illustrate the intended use of the framework. A draft can differ from the delivered markup while retaining a pattern of interventions consistent with the modeled decisions. The two coordinates do not reveal which combination of negotiated terms would best serve the client in that matter. That judgment depends on the attorney's understanding of the deal and the client's priorities.

The answer to the first research question is therefore qualified. Live records support constructing an estimated acceptance band from recurring attorney decisions and their context. They do not directly reveal whether every modeled alternative belongs to the client's acceptance set. Band membership also depends on the permitted disagreement in the acceptance rule. Under stricter tolerances recalibrated on the current reviews, 79\% of first-round delivered markups remained inside, compared with 21\% of first-round agent drafts. The counterparty drafts and mean random-markup comparisons remained outside. The distinction between these groups persisted, but the change in coverage shows why the estimated boundary requires further assessment using alternative drafts (Appendix~\ref{app:draft-comparisons}).

\begin{table}[!htbp]
\centering\small
\caption{Draft comparisons for the 14 first-round reviews. Each prediction uses revisions from the other matters and none from the matter being tested. Recall and precision are medians across reviews. In-band rates give the percentage reaching at least 50\% modeled acceptance among simulated profiles. For each review, 100 random markups make the same number of changes as the delivered markup. Their scores are averaged before taking medians or applying the threshold.}
\label{tab:drafts}\medskip
\begin{tabular}{@{}lrrr@{}}
\toprule
& \multicolumn{2}{c}{\textbf{Median}} & \textbf{In band}\\
\cmidrule(lr){2-3}
\textbf{Draft} & \textbf{Recall} & \textbf{Precision} & ($\alpha_x\ge\frac12$)\\
\midrule
Counterparty draft as received & 0.00 & 0.92 & 0\%\\
Random markup, same number of changes & 0.24 & 0.59 & 0\%\\
Agent's draft $\hat y$ & 0.58 & 0.66 & 43\%\\
Delivered markup $y^\star$ & 0.65 & 0.67 & 100\%\\
Act where predicted action rate is at least 0.5 & 0.54 & 0.87 & 64\%\\
\bottomrule
\end{tabular}
\end{table}

\FloatBarrier
\subsection{The model predicts individual attorney revisions}
\label{sec:prediction}

The answer to the second research question is that the model predicts where attorneys make changes, while leaving substantial uncertainty about individual decisions. We reserved every revision from a test matter, estimated the model from the other matters, and then compared its predictions with the reserved decisions. Across these tests, the area under the receiver operating characteristic curve (AUC) was 0.85. To interpret this value, consider drawing one position the attorney changed and one the attorney left unchanged. The model gave the changed position a higher probability of intervention in about 85\% of such comparisons, counting ties as one half. This percentage describes how often the model correctly orders changed and unchanged positions, rather than its accuracy across all individual decisions.

This distinction matters because attorneys changed only about 8\% of positions. Predicting no changes anywhere would agree with about 92\% of individual decisions, but assigning every position the same probability would yield a chance-level AUC of 0.5. The model's AUC of 0.85 shows that it separates more likely interventions from less likely ones. Performance varied across first-round reviews, with AUC ranging from 0.75 to 0.96. These predictions concern whether the delivered markup changes a position, but they do not assess the quality of its wording.

The predictions were informative about both kinds of change attorneys made to the agent's draft. Among positions the agent left unchanged, higher predicted action probabilities identified attorneys' additions with an AUC of 0.83. Among proposed actions, lower probabilities identified proposals attorneys removed with an AUC of 0.79. The model could therefore help identify where an agent's choices are more likely to change during review. Adding the agent draft as a predictor raised overall AUC to 0.88. That gain includes predicting which existing proposals attorneys retain, since the delivered markup contains retained proposals as well as newly introduced changes (Appendix~\ref{app:record}).

\begin{figure}[!htbp]
\centering
\includegraphics[width=\textwidth]{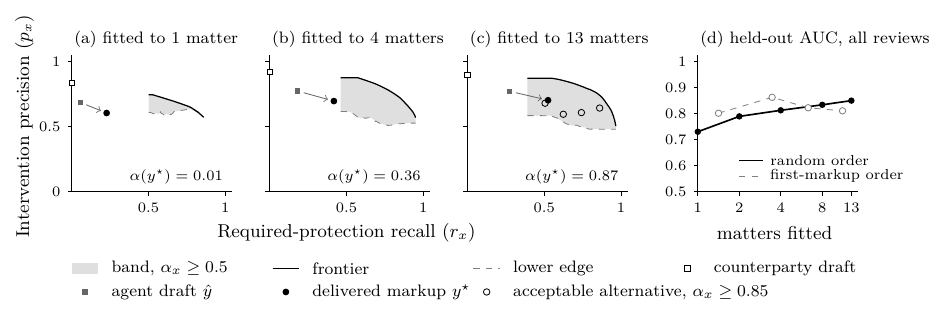}
\caption{Estimating attorney decisions from additional matters. (a)--(c)~The estimated band for the review in panel 7 of Figure~\ref{fig:multiples}, using 1, 4, and all 13 other matters. These panels progress by training-set size along one nested random ordering, not by calendar date. The hollow square denotes the counterparty draft. The arrow connects the agent draft $\hat y$ to the delivered markup $y^\star$. Hollow circles in (c) are candidate drafts passing the rule for at least 85\% of simulated reviewer profiles. (d)~Prediction across matters. The solid curve pools reserved decisions from all 14 matters at each training-set size. The dashed curve orders matters by the date of their first delivered markup and predicts each using matters earlier in that ordering, grouped by the number available. An AUC of 0.5 indicates chance ordering of changed and unchanged positions, and 1 indicates perfect ordering. The date ordering applies to matters, not to every review within them (Appendix~\ref{app:learning}).}
\label{fig:learning}
\end{figure}

Additional matters improved the model's predictions. AUC rose from 0.73 with one training matter to 0.85 with 13 (Figure~\ref{fig:learning}d). Thus, patterns learned from additional matters helped identify likely interventions in a matter whose revisions the model had not seen. For the example review, modeled acceptance of the delivered markup rose from about 1\% to 87\% over the same increase in training data. The attorney's work product did not change. The model's estimate became more consistent with the same delivered work. This improvement supports estimating recurring judgments from additional matters.

Recorded negotiation history also contributed to prediction. Including earlier decisions in the matter improved predictive scores in 79\% of matters. The remaining matters had only one review, so negotiation history supplied no additional information. The comparison ordered by first-markup date retained predictive ability, although performance varied with the stage of the sequence (Figure~\ref{fig:learning}d). These results support using recurring decisions and their recorded context to predict decisions on other matters. The more detailed history and timing comparisons are reported in Appendices~\ref{app:diagnostics} and~\ref{app:evaluation}.

\FloatBarrier
\subsection{What the estimates imply for reward signals}
\label{sec:implications}

The predictive results reflect recurring patterns as well as variation between decisions. About half of the variance in the model's underlying tendency to act was associated with the recurring position. Recorded context accounted for 6.2\% and differences between reviews for 6.5\%. The remaining 37.6\% was residual variation at individual decisions (Appendix~\ref{app:shared}). These percentages describe components of the statistical model, not shares of legal judgments explained correctly. They show that the fitted model contains a substantial shared component while leaving room for choices it cannot predict from those components.

Two explanations for that remaining variation matter for learning from revisions. Attorneys can make different choices because the record or its representation omits relevant circumstances. They can also choose different, appropriate ways to pursue a client's objectives. Supporting comparisons are consistent with the second explanation but do not distinguish it fully from the first. For example, attorneys reconsidered some choices between saved versions, and the model was more uncertain at those positions. Such changes can reflect a choice among alternatives, new information, or a developing negotiation strategy. Additional client-request indicators did not improve prediction, but that does not establish that the model captures every relevant instruction or tradeoff. Appendix~\ref{app:variation} examines these comparisons, including differences between partner-led groups.

These limits determine what the estimated band can establish. The delivered markups provide observed examples of client-accepted work. Model-based attorney acceptance extends that evidence to alternatives that were not delivered. The rule permits specified amounts of disagreement with simulated profiles, and changing those allowances changes which drafts fall inside the estimated band. Its lower coverage of later-round delivered markups indicates that the same rule may not represent every negotiation stage equally well. None of these statistical comparisons establishes that a client could have obtained more favorable terms.

The scope is also limited by the sample and the decision representation. The study uses 14 matters from one firm and one practice area. Decisions within matters are related, so 8,606 decisions do not constitute 8,606 independent tests of generalization. The model estimates whether to intervene at a recurring position. It cannot assess the legal adequacy of the resulting language, and its two summary coordinates cannot express every context-dependent tradeoff. Testing additional firms, practice areas, and negotiation stages would establish how far the empirical findings extend.

One possible way to resolve some of the open questions is to have several attorneys review the same matter with the same information and assess candidate alternatives~\cite{kahneman2021noise}. This design would help distinguish differences attributable to matter context from differences between attorneys. It would also test whether the model assigns acceptance to alternatives those attorneys regard as appropriate, rather than judging acceptance only by resemblance to observed decisions.

The contribution to reinforcement learning is a framework for constructing reward signals from live legal work. Instead of rewarding exact reproduction of one markup, a drafting environment could score how well a candidate fits a modeled range of contextually supported decisions. The action probabilities could supply graded training targets~\cite{hinton2015distilling, peterson2019human}, and modeled acceptance could supply a candidate reward for optimization from human feedback~\cite{christiano2017preferences, schulman2017ppo}. Such a reward would need substantive checks of wording and client instructions as well as tests of its behavior during optimization.

This study estimates and evaluates the signal. It does not train a drafting policy with it. Continual learning would add a further step, updating the estimates as new attorney reviews arrive and testing whether the resulting system produces better work. The present findings support that next investigation while preserving the central distinction between reproducing one attorney's choices and recognizing a range of appropriate choices.

\clearpage
\bibliographystyle{unsrt}
\bibliography{references}

\begin{thebibliography}{10}

\bibitem{guitton2025opentexture}
Clement Guitton, Aurelia Tam{\`o}-Larrieux, Simon Mayer, and Gijs van Dijck.
\newblock The challenge of open-texture in law.
\newblock {\em Artificial Intelligence and Law}, 33:405--435, 2025.

\bibitem{raiffa2002}
Howard Raiffa, John Richardson, and David Metcalfe.
\newblock {\em Negotiation Analysis: The Science and Art of Collaborative
  Decision Making}.
\newblock Harvard University Press, 2002.

\bibitem{lax2006}
David~A. Lax and James~K. Sebenius.
\newblock {\em 3-{D} Negotiation: Powerful Tools to Change the Game in Your
  Most Important Deals}.
\newblock Harvard Business School Press, 2006.

\bibitem{grossman2011tar}
Maura~R. Grossman and Gordon~V. Cormack.
\newblock Technology-assisted review in e-discovery can be more effective and
  more efficient than exhaustive manual review.
\newblock {\em Richmond Journal of Law and Technology}, 17(3), 2011.

\bibitem{voorhees2000variations}
Ellen~M. Voorhees.
\newblock Variations in relevance judgments and the measurement of retrieval
  effectiveness.
\newblock {\em Information Processing and Management}, 36(5):697--716, 2000.

\bibitem{lewis1995}
David~D. Lewis.
\newblock Evaluating and optimizing autonomous text classification systems.
\newblock In {\em Proceedings of SIGIR}, 1995.

\bibitem{sutton2018reinforcement}
Richard~S. Sutton and Andrew~G. Barto.
\newblock {\em Reinforcement Learning: An Introduction}.
\newblock MIT Press, second edition, 2018.

\bibitem{christiano2017preferences}
Paul~F. Christiano, Jan Leike, Tom Brown, Miljan Martic, Shane Legg, and Dario
  Amodei.
\newblock Deep reinforcement learning from human preferences.
\newblock In {\em Advances in Neural Information Processing Systems (NeurIPS)},
  2017.

\bibitem{normlaw2026}
{Norm Law}.
\newblock About {Norm Law}.
\newblock \url{https://www.normlaw.com/about}, 2026.
\newblock Accessed November 25, 2026.

\bibitem{craik1943}
Kenneth J.~W. Craik.
\newblock {\em The Nature of Explanation}.
\newblock Cambridge University Press, Cambridge, 1943.

\bibitem{ha2018worldmodels}
David Ha and J{\"u}rgen Schmidhuber.
\newblock World models.
\newblock {\em arXiv preprint arXiv:1803.10122}, 2018.

\bibitem{kahan1997standardization}
Marcel Kahan and Michael Klausner.
\newblock Standardization and innovation in corporate contracting (or ``the
  economics of boilerplate'').
\newblock {\em Virginia Law Review}, 83(4):713--770, 1997.

\bibitem{smith2006modularity}
Henry~E. Smith.
\newblock Modularity in contracts: Boilerplate and information flow.
\newblock {\em Michigan Law Review}, 104(5):1175--1222, 2006.

\bibitem{lord1980}
Frederic~M. Lord.
\newblock {\em Applications of Item Response Theory to Practical Testing
  Problems}.
\newblock Lawrence Erlbaum Associates, Hillsdale, NJ, 1980.

\bibitem{baayen2008}
R.~H. Baayen, D.~J. Davidson, and D.~M. Bates.
\newblock Mixed-effects modeling with crossed random effects for subjects and
  items.
\newblock {\em Journal of Memory and Language}, 59(4):390--412, 2008.

\bibitem{carpenter2017stan}
Bob Carpenter, Andrew Gelman, Matthew~D. Hoffman, Daniel Lee, Ben Goodrich,
  Michael Betancourt, Marcus Brubaker, Jiqiang Guo, Peter Li, and Allen
  Riddell.
\newblock Stan: A probabilistic programming language.
\newblock {\em Journal of Statistical Software}, 76(1):1--32, 2017.

\bibitem{samuelson1948}
Paul~A. Samuelson.
\newblock Consumption theory in terms of revealed preference.
\newblock {\em Economica}, 15(60):243--253, 1948.

\bibitem{aba2024modelrules}
{American Bar Association}.
\newblock Model rules of professional conduct, rules 1.2(a) and 1.4.
\newblock American Bar Association, 2024.

\bibitem{kahneman2021noise}
Daniel Kahneman, Olivier Sibony, and Cass~R. Sunstein.
\newblock {\em Noise: A Flaw in Human Judgment}.
\newblock Little, Brown Spark, 2021.

\bibitem{hinton2015distilling}
Geoffrey Hinton, Oriol Vinyals, and Jeff Dean.
\newblock Distilling the knowledge in a neural network, 2015.
\newblock arXiv:1503.02531.

\bibitem{peterson2019human}
Joshua~C. Peterson, Ruairi~M. Battleday, Thomas~L. Griffiths, and Olga
  Russakovsky.
\newblock Human uncertainty makes classification more robust.
\newblock In {\em Proceedings of the IEEE/CVF International Conference on
  Computer Vision}, pages 9617--9626, 2019.

\bibitem{schulman2017ppo}
John Schulman, Filip Wolski, Prafulla Dhariwal, Alec Radford, and Oleg Klimov.
\newblock Proximal policy optimization algorithms.
\newblock {\em arXiv preprint arXiv:1707.06347}, 2017.

\end{thebibliography}

\clearpage
\appendix
\numberwithin{equation}{section}
\numberwithin{table}{section}
\section{Model specification and derived quantities}
\label{app:model}

\subsection{Likelihood and priors}

The likelihood is given by Equation~\ref{eq:model}. We assign the following priors to its position, context, and review effects,
\[
\begin{gathered}
\zeta_s\sim N(\bar\zeta_{k(s)},\sigma^2_{k(s)}),\qquad
\bar\zeta_k\sim N(-1.5,1.5^2),\qquad \delta\sim N(0,1),\\
u_m\sim N(0,\sigma_u^2),\qquad v_{mk}\sim N(0,\sigma_{v,k}^2),\qquad w_{md}\sim N(0,\sigma_w^2).
\end{gathered}
\]
The scale parameters $\sigma_k$ and $\sigma_u$ have half-normal $N^+(0,1)$ priors. The parameters $\sigma_{v,k}$ and $\sigma_w$ have half-normal $N^+(0,0.5)$ priors.

The context vector $x_{ms}$ contains indicators of prior-round state and negotiation history. The prior-round indicators depend on position type. For a counterparty addition, they record whether it is new or carried from the preceding round. For a deleted form sentence, they record whether the preceding round contained it, changed it, or also lacked it. For an unprompted position, they record whether its provision contains a new departure, only carried departures, or none. No prior-round shift is applied when that round is unavailable. The history indicators record whether the firm previously changed the position or left it unchanged in a delivered review of the same matter. Review effects apply to individual reviews. All reviews of a matter are reserved together when testing predictions on that matter.

\subsection{Sampling and prediction}

Each fit uses four chains, each with 600 warm-up iterations followed by 500 draws, and a target acceptance rate of 0.9. A fit with $\hat R>1.05$ or more than 10 divergent transitions is rerun with a target acceptance rate of 0.99 and longer warm-up (Appendix~\ref{app:diagnostics}). Reported estimates average over posterior draws.

For a review reserved for testing, we integrate its unknown review effects over their fitted distributions. We use 200 simulated reviews per posterior draw to calculate the firm action rate and joint log predictive density. A position absent from the training records receives a position effect drawn from the fitted distribution for its type.

Log predictive density measures the probability assigned to the observed decisions on a logarithmic scale. Larger values indicate better prediction. Natural logarithms give units of nats. Differences between models are paired by matter, and their reported standard errors describe variation across matters.

\subsection{Reference probabilities and firm action rates}

The reference action probability sets all review effects to zero, $\pi_s=\Phi(\zeta_s+\delta^\top x_{ms})$. The firm action rate averages over their fitted distributions,
\[
\bar y_s=\Phi\big(\Phi^{-1}(\pi_s)/\sqrt{1+\sigma_u^2+\sigma_{v,k(s)}^2+\sigma_w^2}\big).
\]
Within each posterior draw and position type, this is an increasing function of $\pi_s$, so the two quantities order positions identically. At the fitted standard deviations, $\sigma_u=0.10$ and $\sigma_w=0.30$. The type-specific values of $\sigma_v$ are 0.20, 0.59, and 0.14 for counterparty additions, deletions, and unprompted positions, respectively. A reference probability of $\pi_s=0.05$ consequently corresponds to a firm action rate between 0.06 and 0.09, depending on type. These probabilities describe recurring decisions rather than the economic or legal value of individual terms.

\subsection{Simulated profiles and acceptance tolerances}

Acceptance calculations use 12 posterior draws from the fit excluding the test matter. For each draw, we generate 80 reviewer profiles by sampling $u_j$, $v_{jk}$, and $w_{jd}$ from their fitted distributions, giving 960 profiles per review. They represent model-based patterns of action probabilities, not assessments collected from additional attorneys.

For profile $j$, the quantity $\sum_s\pi_{js}^2$ in Equation~\ref{eq:consensus} is the expected agreement weight of its own sampled actions. The quantity $\sum_s\pi_{js}(1-\pi_{js})$ is their expected disagreement weight. The acceptance rule compares a candidate's weighted actions with these two reference quantities. Neither is a direct measure of client benefit.

We calibrate the tolerances using drafts generated from the simulated profiles. The delivered markups are not calibration targets. For each test review and each check in Equation~\ref{eq:consensus}, we compute the fraction of profiles for which each sampled draft passes. We choose the smallest tolerance at which the median of these fractions reaches 90\%. The main analysis fixes the tolerances at $\tau_r=0.60$ and $\tau_p=1.45$, calibrated on an earlier fitted corpus. That corpus overlaps the current sample, so tolerance calibration is not independent of all matters reserved for testing. The prediction AUC is calculated from action probabilities and does not depend on these tolerances. Repeating the procedure on the current 20 reviews gives median tolerances of $\tau_r=0.50$ and $\tau_p=1.03$, rounded to two decimal places. Section~\ref{sec:band} reports how the stricter rule changes coverage of delivered and comparison drafts.

\subsection{Context variants}

We compare three context specifications, always reserving all reviews of the test matter. The first uses prior-round state alone. The second adds negotiation history and is the main model. The third also includes the agent's draft (Appendix~\ref{app:record}). Adding history improves the joint log predictive density by $65\pm26$ nats, with better predictions in 11 of 14 matters, and raises pooled AUC from 0.84 to 0.85.

We separately add four client-request indicators to the main model and to the variant containing the agent draft. Two indicators identify unmet requests originating in the term sheet or in other client instructions. The other two identify requests already met and points conceded by the client. Adding these indicators changes joint log predictive density by $-73\pm35$ nats for the main model and $-13\pm15$ nats for the agent-draft variant. Predictions improve in five and six of the 14 matters, respectively. Pooled AUC changes from 0.85 to 0.84 for the main model and remains 0.88 for the agent-draft variant. Appendix~\ref{app:requests} discusses the limits of this comparison.

\section{Fit diagnostics}
\label{app:diagnostics}

\subsection{Convergence}

The main analysis uses 101 fits. These comprise the main model and two context variants, each fitted to all 14 matters and with each matter reserved for testing, plus fits to nested subsets of 1, 2, 4, and 8 training matters for each test matter. Across these fits, the largest $\hat R$ was 1.05 and the smallest bulk effective sample size was 105. Each fit had at most nine divergent transitions among 2,000 post-warm-up draws. Eight required the stricter sampling settings described in Appendix~\ref{app:model}.

The date-ordered analysis adds 13 fits to earlier matters and further fits to the eight most recent earlier matters. These reached $\hat R\le1.03$ with at most five divergent transitions. The 30 additional fits with client-request indicators reached $\hat R\le1.03$ with at most one divergent transition. These diagnostics describe sampling behavior. They do not establish that the model includes every relevant feature of attorney judgment.

\subsection{Predictive checks}

\begin{figure}[ht]
\centering
\includegraphics[width=\textwidth]{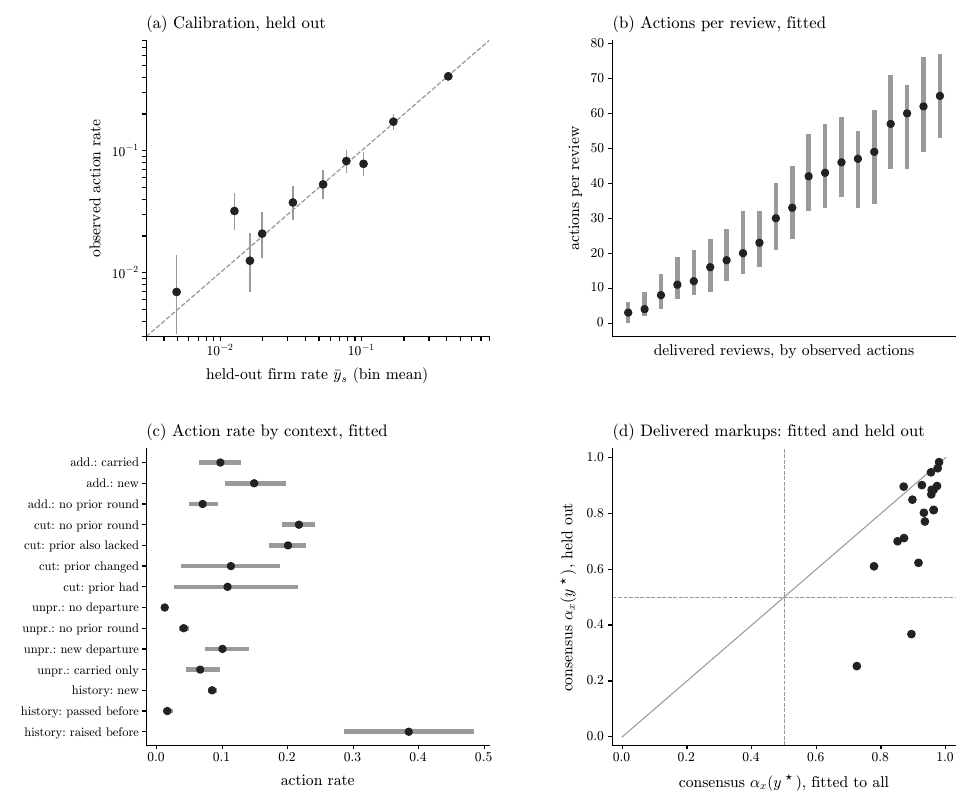}
\caption{Checks of predicted decisions and modeled acceptance. (a)~The 8,606 decisions reserved for testing, grouped into 12 equal-count bins of predicted firm action rate $\bar y_s$. Points and intervals give observed action rates and their 90\% intervals. Both axes use logarithmic scales, and the dashed line denotes equality. (b)~Observed action counts in each review (points) and 90\% intervals from 1,000 simulated reviews (bars), using the model fitted to all 14 matters. (c)~The corresponding check for action rates by context state. (d)~Modeled acceptance of each delivered markup with its matter excluded from fitting, compared with its acceptance when all matters are included. Dashed lines mark the band's threshold of one half of simulated profiles.}
\label{fig:diagnostics}
\end{figure}

Predicted action probabilities broadly tracked observed frequencies on matters reserved for testing (Figure~\ref{fig:diagnostics}a). Across bins of predicted probability, observed rates ranged from about 0.5\% to 40\%. The low-probability bins contained fewer actions and showed more variation around the predicted rates.

Checks using all 14 matters in fitting also reproduced several features of the observed reviews. The number of actions in every delivered review fell within the corresponding 90\% interval from 1,000 simulated reviews (Figure~\ref{fig:diagnostics}b). Simulated action rates also tracked differences between context states, including higher rates at positions changed in an earlier review and lower rates at positions previously left unchanged (Figure~\ref{fig:diagnostics}c). These are checks of fit to the observed sample, rather than additional tests on new matters.

Modeled acceptance was lower when the matter's own revisions were excluded from fitting in 18 of the 20 reviews (Figure~\ref{fig:diagnostics}d). Two delivered markups fell below the band's threshold in that test. Both crossed the threshold when their matters were included in fitting. The model therefore represented their observed decisions more closely after seeing them. This comparison concerns sensitivity to the training records, not a change in the acceptability of the delivered work.

\subsection{Predictions ordered by first-markup date}

Ordering matters by the date of their first delivered markup gives pooled test AUCs of 0.80 with one or two earlier matters, 0.86 with three or four, 0.82 with five to eight, and 0.81 with nine to thirteen (Figure~\ref{fig:learning}d). The nested random-subset comparison ranges from 0.73 to 0.85 as training size increases. The date-ordered groups contain different test matters, so their differences need not reflect changes in performance with experience alone. All reviews of an earlier matter enter training, including any later reviews. The comparison is consequently ordered by the start of the observed work on each matter, rather than a strict replay of information available on every review date.

Six matters had at least eight predecessors. For these matters, we compared training on the eight most recent earlier matters with training on eight randomly selected other matters. The recent-matter models changed joint log predictive density by $-55\pm51$ nats in total and improved prediction in two of six matters. Training on all earlier matters gave a change of $-15\pm35$ nats and improved prediction in four of six. These comparisons provide no clear advantage for more recent training matters in this sample. They do not resolve changes in attorney decisions over longer periods.

\section{The agent draft as a predictor}
\label{app:record}

Adding the agent draft to the recorded context improved prediction of delivered decisions, raising AUC from 0.85 to 0.88 (Table~\ref{tab:record}). The draft enters as an indicator of whether the agent proposed an action, with an unchanged position as the reference. In the model fitted to all matters, an agent proposal increased the underlying probit tendency to act by 1.65, with a 90\% interval of 1.52 to 1.79. This coefficient describes an association on the model's latent scale, not a fixed percentage-point increase in action probability or a causal effect of showing the proposal.

The delivered markup contains retained agent proposals and changes introduced during attorney review. Attorneys retained actions at 328 of the 771 positions where the agent proposed them, or 43\%, and removed 443 proposed actions. They added 321 actions at positions the agent left unchanged. The gain from including the draft therefore includes predicting which existing proposals attorneys retain. Retention here concerns the action indicator. It does not establish whether the attorney preserved or rewrote the agent's wording.

The main model, which excludes the agent draft as a predictor, also anticipated changes during review. Among positions the agent left unchanged, higher firm action rates identified attorney additions with an AUC of 0.83. Among proposed actions, lower firm action rates identified removals with an AUC of 0.79. These results support predicting where an agent's draft is likely to change. They do not assess the legal adequacy of any particular proposal.

\begin{table}[ht]
\centering\small
\caption{Prediction of 20 delivered reviews comprising 8,606 decisions. Each model is estimated from the other matters, reserving all reviews of the test matter. Score is joint log predictive density per decision, in nats. Gain is the change in joint log predictive density summed over all reviews, relative to the preceding row, with the paired standard error across matters and the count of matters improved. AUC measures the ordering of changed and unchanged positions.}
\label{tab:record}\medskip
\begin{tabular}{@{}lrrr@{}}
\toprule
\textbf{Context} & \textbf{Score} & \textbf{Gain} & \textbf{AUC}\\
\midrule
prior-round state & $-0.209$ & --- & 0.84\\
+ history in the matter & $-0.201$ & $65\pm26$ \ (11/14) & 0.85\\
+ agent's draft & $-0.177$ & $205\pm77$ \ (11/14) & 0.88\\
\bottomrule
\end{tabular}
\end{table}

\section{Supporting evaluations}
\label{app:evaluation}

\subsection{Draft comparisons}
\label{app:draft-comparisons}

The draft comparisons test whether the estimated band distinguishes observed attorney work from simple reference choices. We compared each delivered markup with the received counterparty draft, the agent's first draft, random markups, and a majority-rule draft. The received draft has no actions relative to itself. For each review, we generated 100 random markups, each acting at the same number of positions as the delivered markup, selected uniformly without replacement. We averaged their recall, precision, and consensus within the review. The random-markup row in Table~\ref{tab:drafts} summarizes those review-level averages. A review is counted as inside the band when its mean random-markup consensus reaches one half. This count does not establish that every individual random markup was rejected. The majority-rule draft acts wherever the predicted firm action rate is at least one half.

To display the estimated band, we generated 1,200 drafts from the fitted review distribution and 600 from a variant with twice the standard deviation of the overall review effect. We also generated drafts that act at successively more positions in descending order of reference action probability. We scored each candidate with the same acceptance rule. These candidates provide a finite approximation to the region shown in the figures. They do not enumerate every possible markup or independently establish client acceptability.

The plot uses candidates whose modeled acceptance is at least one half. Its upper edge joins their nondominated recall--precision points. The lower edge uses the third percentile of precision within 30 recall-quantile bins, smoothed by a seven-bin moving average. The filled region closes vertically at the minimum and maximum recall among accepted candidates. The sharp left edge therefore marks the lowest recall reached by the accepted candidates generated for that plot. The acceptance rule determines which candidates qualify, but the finite sample and plotting procedure also affect the displayed boundary. It should not be read as an analytically determined threshold for client protection or deal favorability.

The main comparisons use tolerances fixed at $\tau_r=0.60$ and $\tau_p=1.45$, calibrated on the earlier corpus. Recalibration on the current 20 reviews gives median tolerances of $\tau_r=0.50$ and $\tau_p=1.025$. At those settings, 11 of 14 first-round delivered markups and three agent drafts are inside their bands. Across all 20 reviews, the corresponding counts are 15 and five. The counterparty drafts and mean random-markup comparisons remain outside in all reviews under both settings. This sensitivity analysis changes the acceptance rule while retaining the fitted action probabilities.

\subsection{Learning from additional matters}
\label{app:learning}

The training-size comparison asks whether more matters improve predictions on a separate matter. For each test matter, we drew one seeded random ordering of the other 13 matters. We fitted the model to nested subsets of 1, 2, 4, and 8 matters and to all 13. Each larger subset contained the smaller ones. We pooled predictions for the reserved decisions across all 14 matters to calculate AUC at each training size. The resulting values were 0.730, 0.789, 0.813, 0.834, and 0.850.

We also ordered matters by their first delivered markup and predicted each from matters earlier in that ordering. All included reviews of those training matters were retained. The ordering therefore does not require every training review to precede the test review. This is a comparison ordered by first-markup date, rather than a strict prospective evaluation at each review date. To assess whether recent work was more informative, we compared predictions from the eight most recent earlier matters with predictions from eight randomly selected other matters. Six matters had enough predecessors for this comparison. Appendix~\ref{app:diagnostics} reports the temporal results and their uncertainty.

\subsection{Sources of variation and supporting comparisons}
\label{sec:learns}
\label{app:shared}

To describe the structure captured by the model, we decomposed variance in its latent tendency to act into position, context, review, and residual components. These are shares on the probit scale, not percentages of correctly predicted decisions. The recurring position accounted for 49.7\%, including 11.1\% associated with position type and 38.6\% with differences within types. Recorded context accounted for 6.2\%. Review effects contributed 6.5\%, comprising 0.4\% for overall activity, 3.0\% for differences by position type, and 3.1\% for differences by document. Residual variation accounted for 37.6\%.

The fitted context effects followed negotiation history. New counterparty additions had a probit shift of $+0.52$, compared with $+0.08$ for carried additions. A position passed over in an earlier review had a shift of $-0.60$. The probit scale describes the unobserved tendency in Equation~\ref{eq:model}. A given shift does not correspond to a fixed percentage-point change in action probability. Removing negotiation history reduced held-out predictive performance in 11 of 14 matters (Appendix~\ref{app:model}).

A separate comparison examined whether model action rates were associated with assessments of generated edits. We used edits from eight language-model drafting systems on nine matters. These were generated proposals, not the markups delivered by Norm Law. A separate language model judged whether each edit was favorable, neutral, or adverse to the client. Of the matched edits, 3,513 received a valid verdict and 382 did not. Among edits at positions with firm action rates at most 0.1, 16\% were judged adverse. The corresponding shares were 10\% at rates above 0.1 and at most 0.5, and 4\% above 0.5. The association is consistent with action rates containing information relevant to client interests. However, the verdicts are automated assessments of generated proposals. Their agreement with clients or independent legal reviewers was not established, and they do not assess the firm's delivered outcomes.

We also used simulated reviews to estimate how often a second review would repeat an action in a delivered markup. The estimated share was 26.6\%, compared with 7.6\% for independent actions at the firm's overall rate. The simulated reviews therefore repeated delivered actions more often than the overall action rate alone would predict. Weighting the actions by the reference probabilities used in recall raised estimated agreement to 46.1\%. This weighting emphasizes more commonly chosen interventions. It does not imply that an unshared action was unnecessary or that an unchanged position lacked appropriate protection. These comparisons use the fitted model, rather than observed second reviews of the same matters.

\subsection{Variation between reviews}
\label{sec:practice}
\label{app:variation}

Unpredicted choices can reflect unrecorded context, variation in attorney judgment, or both. The following comparisons examine parts of these explanations. None holds every relevant circumstance constant across attorneys or matters.

\subsubsection{Client requests}
\label{app:requests}

The client-request comparison tests whether additional coded instructions improve prediction beyond recurring positions and negotiation history. The indicators include requests already satisfied by the received text and points conceded by the client, as well as requests requiring attention (Section~\ref{sec:case}). They therefore identify context associated with a position, not a set of mandatory edits. For example, preserving a right already present in the received draft may fulfill an instruction without changing any text.

An action was recorded in 86 of 738 decisions associated with a coded request, or about 12\%, compared with 563 of 7,868 other decisions, or 7\%. These percentages measure changes to received text. They do not measure the fraction of instructions fulfilled, and an unchanged position does not establish that a request was disregarded.

Adding the indicators reduced pooled test AUC from 0.85 to 0.84. Joint log predictive density changed by $-73\pm35$ nats, with the uncertainty given by the paired standard error across matters. It improved in five of 14 matters. When the agent draft was already included, the log-score change was $-13\pm15$ nats and AUC stayed at 0.88 (Appendix~\ref{app:model}). Recorded requests did not improve prediction in these comparisons. The result does not establish that client instructions are unimportant or that all relevant information was already captured. The coding and the available records can omit distinctions that affected an attorney's choices.

\subsubsection{Changes between saved versions}

We examined the attorney saves in the October provenance snapshot for the reviews included in the current corpus. Six reviews across five matters had the required saves. A decision was eligible when its position appeared in at least two saved versions. We recorded a reversal when its action indicator changed between 0 and 1, and a withdrawal when an action in a saved version was absent from the delivered markup.

The saved versions contained reversals at 94 of 1,761 eligible decisions, or 5.3\%, and 50 actions were withdrawn before delivery. A score that increases as the predicted action rate approaches 0.5 ranked reversals above stable decisions with AUC 0.79. These observations are consistent with attorneys reconsidering choices at positions where the model is uncertain. Saved versions can also reflect new information or other changes during review, so reversals do not by themselves establish that the alternatives were equally acceptable.

\subsubsection{Partner-led groups}

We compared first-round reviews from two groups of matters associated with different supervising partners, denoted A and B. Each group contained four matters. The grouping identifies the associated partner, who did not necessarily make every recorded change.

We measured document similarity as the mean pairwise Jaccard overlap of recurring positions, restricted to document types present in both matters. Jaccard overlap is the number of positions common to two sets divided by the number in their union. Action agreement averages, over delivered actions, the frequency with which the group's other reviews changed the same position. A value of 0.5 would mean that those actions appeared in half of the other eligible reviews on average. Only positions present in at least two reviews were eligible. If $\tilde\pi_{ms}$ denotes this empirical frequency excluding review $m$, weighted coverage was calculated as
\[
\frac{\sum_{m,s}y^\star_{ms}\tilde\pi_{ms}^{\,2}}
     {\sum_{m,s}y^\star_{ms}\tilde\pi_{ms}}.
\]
Weighted coverage gives more emphasis to actions that recur across the group's reviews. An action occurring in all the other eligible reviews contributes weight 1 to both sums. One occurring in half of those reviews contributes 0.25 to the numerator and 0.5 to the denominator. These empirical weights differ from the fitted reference action probabilities used elsewhere in the paper. Two positions attributed to document-extraction artifacts were excluded.

\begin{table}[htbp]
\centering\small
\caption{Similarity within two partner-led groups of four first-round matters each. Position overlap is mean Jaccard similarity within shared document types, from 0 for no overlap to 1 for identical position sets. Action agreement measures recurring actions. Weighted coverage emphasizes actions common to the group's other reviews. The text defines both agreement measures.}
\label{tab:practice}\medskip
\begin{tabular}{@{}lcccc@{}}
\toprule
& & \textbf{Position overlap} & \multicolumn{2}{c}{\textbf{Agreement}}\\
\cmidrule(lr){3-3}\cmidrule(l){4-5}
& \textbf{Matters} &  & actions & weighted coverage\\
\midrule
Group A & 4 & 0.60 & 0.49 & 0.88\\
Group B & 4 & 0.55 & 0.23 & 0.82\\
\bottomrule
\end{tabular}
\end{table}

The groups had action agreement of 0.49 and 0.23, whereas weighted coverage was 0.88 and 0.82 (Table~\ref{tab:practice}). The smaller difference after weighting indicates that the actions most common within each group were more consistently shared than actions overall. One-sided exact permutation tests over all 70 assignments of the eight matters gave $p=0.20$ for position overlap, $p=0.10$ for action agreement, and $p=0.31$ for weighted coverage. These probabilities compare the observed differences with those obtained by relabeling the matters while keeping group sizes fixed. They do not establish equivalence of the groups.

These results are consistent with greater variation in less widely shared actions, but the comparison is small and observational. Similar position overlap does not match matters on client needs, transaction economics, or information conveyed outside the recorded documents. Those differences remain possible explanations for part of the observed variation.

\end{document}